\pdfoutput=1
\documentclass[11pt,letterpaper]{article}

\usepackage[T1]{fontenc}
\usepackage{amsmath}
\usepackage{amssymb}
\usepackage{booktabs}
\usepackage{caption}
\usepackage{float}
\usepackage[margin=1in]{geometry}
\usepackage{graphicx}
\usepackage{indentfirst}
\usepackage{microtype}
\usepackage[defaultsups]{newtxtext}
\usepackage{newtxmath}
\usepackage[super,comma,sort&compress]{natbib}
\usepackage{mciteplus}
\usepackage{natmove}
\usepackage{placeins}
\usepackage{flafter}
\usepackage{xcolor}
\usepackage{xurl}

\graphicspath{{figures/}{../figures/}}

\title{Doubles Connected Moments: Linearized Coupled-Cluster Doubles Limit and Stable Krylov Evaluation}
\author{Tianzong Mao$^{1,2,3}$ and Wenjie Dou$^{2,3,*}$}
\date{}

\begin{document}

\maketitle

\begin{center}
\small
1. Department of Physics, School of Science, Westlake University, Hangzhou, Zhejiang 310024, China \\
2. Department of Chemistry, School of Science, Westlake University, Hangzhou, Zhejiang 310024, China \\
3. Institute of Natural Sciences, Westlake Institute for Advanced Study, Hangzhou, Zhejiang 310024, China \\
Email: maotianzong@westlake.edu.cn \\
*Author to whom correspondence should be addressed: douwenjie@westlake.edu.cn
\end{center}

\begin{abstract}
The doubles connected-moments (DCM) expansion provides a tractable route to molecular correlation energies, yet its high-order limit has been masked by numerical instabilities. Here, we first show that the DCM Hankel equations are algebraically equivalent to the linearized coupled-cluster doubles (LCCD) equations projected onto a Krylov subspace, so the DCM sequence recovers the fixed-reference LCCD energy once the subspace closes. We then show that evaluating this sequence with raw power moments suffers from severe Hankel ill-conditioning, causing high-order convergence to stall, and that this instability is largely reduced by switching to Chebyshev moments. Next, a fully reorthogonalized Lanczos formulation implicitly matches all DCM moments while avoiding the Hankel matrix, eliminating the remaining moment ill-conditioning; combining it with diagonal preconditioning strongly accelerates convergence toward LCCD. Numerical tests across 55 closed- and open-shell species confirm that stable DCM sequences consistently converge to the fixed-reference LCCD energy, with converged LCCD giving smaller overall errors than finite-order DCM on the same orbitals and orbital-denominator preconditioning halving the median Lanczos operator count for closed-shell systems.
\end{abstract}

\section{Introduction}

Hartree--Fock (HF) theory approximates a molecular electronic state with a single Slater determinant.\cite{Roothaan1951} Because this description neglects electron correlation, post-HF methods such as M\o ller--Plesset perturbation theory,\cite{MollerPlesset1934} configuration interaction,\cite{Shavitt1977CI} and coupled-cluster theory\cite{BartlettMusial2007} are needed for accurate energies. Moment expansions provide an alternative route to correlation energies through expectation values of powers of the Hamiltonian.\cite{HornWeinstein1984} This approach originated with the $t$-expansion of Horn and Weinstein.\cite{HornWeinstein1984} They expanded an imaginary-time energy function around $t=0$, using connected moments as the Taylor coefficients. When the reference state has nonzero overlap with the ground state, this function approaches the ground-state energy at long imaginary times.\cite{HornWeinstein1984}

In 1987, Cioslowski introduced the connected-moments expansion (CMX) to estimate this long-time limit from a finite set of moments.\cite{Cioslowski1987PRL} CMX converts the moments into an algebraic energy expression, avoiding explicit imaginary-time propagation.\cite{Cioslowski1987PRL} However, Knowles soon found molecular examples where CMX fails to recover the ground-state energy and proposed a Pad\'e-based alternative.\cite{Knowles1987CMX}

A further obstacle for molecules is the high cost of computing exact moments. Each application of the Hamiltonian generates higher excitation ranks, so the cost grows rapidly with moment order. To make these calculations practical, Ganoe and Head-Gordon developed the doubles connected-moments (DCM) expansion.\cite{GanoeHeadGordon2023} During propagation, DCM retains only the doubly excited intermediates and inserts the resulting approximate moments into the CMX formula. This approximation gave promising correlation energies for small molecules, especially with orbital-optimized reference determinants.\cite{GanoeHeadGordon2023} A subsequent stochastic resolution-of-identity implementation further reduced the computational and storage costs of the contractions.\cite{ZhaoMaoDou2026sRIDCM}

Interpreting the DCM sequence requires knowing which energy it approaches as the order increases, but numerical errors obscure this limit. The CMX formula requires solving a linear system built from a Hankel matrix of connected moments. At high order, this Hankel matrix becomes severely ill-conditioned.\cite{GanoeHeadGordon2023,GolubMeurant2010} Small errors in the moments can therefore cause large changes in the calculated energy.\cite{Higham2002} Rescaling the moments keeps their magnitudes finite, but the linear system itself remains ill-conditioned. Identifying the true high-order limit of DCM, and separating finite-order truncation errors from numerical noise, requires a stable evaluation method.

Previous studies have linked moment expansions to Krylov and coupled-cluster methods in several ways. Earlier work compared CMX with variational Lanczos energies,\cite{Prie1994CMXLanczos} constructed Lanczos matrices from cumulants,\cite{Zhuravlev2022CumulantLanczos} and used CMX to correct coupled-cluster reference wave functions.\cite{Noga2002CMXCC} More recently, Ai et al.\ developed a moment coupled-cluster (mCC) framework to estimate ground-state eigenvalues from approximate Hamiltonian moments.\cite{AiZhaiTolleChan2025} Within that framework, they identified DCM moment generation as a linearized coupled-cluster doubles (LCCD) truncation.\cite{AiZhaiTolleChan2025} In this work, we start directly from the original DCM--CMX energy expression and show that its Hankel equations solve LCCD in the Krylov subspace spanned by the DCM intermediates. Once this subspace closes, the projected solution recovers the exact fixed-reference LCCD energy.

This equivalence allows us to evaluate the DCM energy in better-conditioned bases. Specifically, we compare the original power moments against Chebyshev moments and a fully reorthogonalized Lanczos basis. High-precision tests on a fixed matrix show that numerical errors in the power-moment approach arise during both moment generation and the Hankel solve. Using stable Lanczos calculations across 55 species, we then examine how reference orbitals and finite-order truncation affect accuracy, test whether orbital-denominator and Epstein--Nesbet preconditioning reduce the number of operator applications needed to approach LCCD, and analyze fragment additivity for separated systems.

\section{Theoretical Formulation}

\subsection{The doubles connected-moments expansion}

Let $\lvert\Phi_0\rangle$ be a normalized reference Slater determinant with energy $E_0=\langle\Phi_0\lvert\widehat H\rvert\Phi_0\rangle$. In the Horn--Weinstein formulation, the imaginary-time energy function (with imaginary time denoted by $\tau$ to distinguish it from coupled-cluster amplitudes below) is expanded around $\tau=0$ as\cite{HornWeinstein1984}
\begin{equation}
 \mathcal E(\tau)=
 \frac{\langle\Phi_0\lvert\widehat H e^{-\tau\widehat H}\rvert\Phi_0\rangle}
      {\langle\Phi_0\lvert e^{-\tau\widehat H}\rvert\Phi_0\rangle}
 =\sum_{k=0}^{\infty}\frac{(-\tau)^k}{k!}\mu_{k+1},
 \label{eq:horn-weinstein}
\end{equation}
where $\mu_k$ is the $k$th connected moment of $\widehat H$ with respect to $\lvert\Phi_0\rangle$ (for example, $\mu_1=E_0$ and $\mu_2=\langle\Phi_0\lvert\widehat H^2\rvert\Phi_0\rangle-E_0^2$). Provided $\lvert\Phi_0\rangle$ has nonzero overlap with the ground state, $\mathcal E(\tau)$ approaches the ground-state energy as $\tau\to\infty$. The connected-moments expansion (CMX) estimates this limit algebraically; at order $N\geq2$, it uses connected moments through $\mu_{2N-1}$.\cite{Cioslowski1987PRL,Knowles1987CMX} Shifting the Hamiltonian to $\widehat H-E_0 I$ (where $I$ is the identity) moves the energy zero to $E_0$ and leaves all connected moments of order $k\geq2$ unchanged.\cite{GanoeHeadGordon2023}

Because exact high-order moments generate determinants of arbitrarily high excitation rank, the DCM approximation retains only the doubly excited manifold at each step of the moment recurrence.\cite{GanoeHeadGordon2023} Let $\lvert\Phi_{ij}^{ab}\rangle$ denote the determinant obtained by replacing occupied spin orbitals $i,j$ with virtual spin orbitals $a,b$ in $\lvert\Phi_0\rangle$. The orthogonal projector onto the doubles space is
\begin{equation}
 P_D=\sum_{\substack{i<j\\a<b}}
 \lvert\Phi_{ij}^{ab}\rangle\langle\Phi_{ij}^{ab}\rvert,
 \label{eq:doubles-projector}
\end{equation}
where the ordered index pairs count each determinant once. Starting from the reference-to-doubles coupling vector $g$, DCM propagates intermediates using the shifted doubles Hamiltonian $H_D$,
\begin{equation}
 \begin{gathered}
 g_{ij}^{ab}=\langle\Phi_{ij}^{ab}\lvert\widehat H\rvert\Phi_0\rangle
 =\langle ij\Vert ab\rangle,\\
 H_D=P_D(\widehat H-E_0I)P_D=P_D\widehat H P_D-E_0P_D,
 \end{gathered}
 \label{eq:projected-hamiltonian}
\end{equation}
where $\langle ij\Vert ab\rangle$ is an antisymmetrized two-electron integral. In the real, orthonormal doubles basis of Eq.~\eqref{eq:doubles-projector}, $H_D$ is symmetric (with $\mathsf T$ denoting transpose).

In the original DCM notation, the first intermediate is $(ij\Vert ab)_1=g_{ij}^{ab}$, and each application of $H_D$ advances the recurrence by one step:\cite{GanoeHeadGordon2023}
\begin{equation}
 (ij\Vert ab)_n=(H_D^{n-1}g)_{ij}^{ab},
 \qquad n\geq1.
 \label{eq:dcm-vector-recurrence}
\end{equation}
Contracting an intermediate with itself yields an even-order approximate moment, whereas contracting two consecutive intermediates yields an odd-order moment. By the symmetry of $H_D$,
\begin{equation}
 \begin{aligned}
 \mu_{2n+2}^D
 &=(H_D^ng)^{\mathsf T}(H_D^ng)
 =g^{\mathsf T}H_D^{2n}g,\\
 \mu_{2n+3}^D
 &=(H_D^ng)^{\mathsf T}(H_D^{n+1}g)
 =g^{\mathsf T}H_D^{2n+1}g,
 \qquad n\geq0,
 \end{aligned}
 \label{eq:dcm-odd-even}
\end{equation}
where the superscript $D$ denotes the doubles approximation. In compact form, $\mu_{k+2}^D=g^{\mathsf T}H_D^k g$ for all $k\geq0$. Because the highest required moment at order $N$, $\mu_{2N-1}^D$, contracts $H_D^{N-2}g$ with $H_D^{N-1}g$, generating all moments up to $\mu_{2N-1}^D$ requires only $N-1$ applications of $H_D$.

Inserting these approximate moments into the order-$N$ CMX energy formula yields the $r\times r$ Hankel linear system $U\zeta=c$, with dimension $r=N-1$:\cite{GanoeHeadGordon2023}
\begin{equation}
 \begin{bmatrix}
 \mu_3^D & \mu_4^D & \cdots & \mu_{N+1}^D\\
 \mu_4^D & \mu_5^D & \cdots & \mu_{N+2}^D\\
 \vdots & \vdots & \ddots & \vdots\\
 \mu_{N+1}^D & \mu_{N+2}^D & \cdots & \mu_{2N-1}^D
 \end{bmatrix}
 \begin{bmatrix}\zeta_2\\ \zeta_3\\ \vdots\\ \zeta_N\end{bmatrix}
 =
 \begin{bmatrix}\mu_2^D\\ \mu_3^D\\ \vdots\\ \mu_N^D\end{bmatrix},
 \label{eq:dcm-hankel-solve}
\end{equation}
from which the DCM($N$) energy is evaluated as $E_{\mathrm{DCM}(N)}=E_0-c^{\mathsf T}\zeta$. Indexing rows by $p$ and columns by $q$ ($1\leq p,q\leq r$), the entries of Eq.~\eqref{eq:dcm-hankel-solve} are
\[
 c_p=\mu_{p+1}^D,\qquad U_{pq}=\mu_{p+q+1}^D,\qquad
 (\zeta)_q=\zeta_{q+1}.
\]
The offset in $(\zeta)_q=\zeta_{q+1}$ follows the original DCM convention, in which the unknown coefficients are labeled starting from $\zeta_2$. Because $U_{pq}$ depends only on $p+q$, $U$ is a symmetric Hankel matrix.

\subsection{From DCM moments to LCCD amplitudes}

We now show that the DCM Hankel system in Eq.~\eqref{eq:dcm-hankel-solve} is a Krylov-subspace projection of the LCCD amplitude equation. Using Eq.~\eqref{eq:dcm-odd-even} and the symmetry of $H_D$, we first rewrite the entries in row $p$ of Eq.~\eqref{eq:dcm-hankel-solve} as inner products with $H_D^{p-1}g$ on the left:
\begin{equation}
 \begin{aligned}
 c_p&=g^{\mathsf T}H_D^{p-1}g
     =(H_D^{p-1}g)^{\mathsf T}g,\\
 U_{pq}&=g^{\mathsf T}H_D^{p+q-1}g
     =(H_D^{p-1}g)^{\mathsf T}H_D(H_D^{q-1}g).
 \end{aligned}
 \label{eq:cmx}
\end{equation}
Substituting these expressions into row $p$ of $U\zeta=c$ and factoring out $(H_D^{p-1}g)^{\mathsf T}$ gives
\begin{equation}
 \begin{aligned}
 0&=c_p-\sum_{q=1}^{r}U_{pq}\zeta_{q+1}\\
  &=(H_D^{p-1}g)^{\mathsf T}
  \left[g-H_D\left(\sum_{q=1}^{r}\zeta_{q+1} H_D^{q-1}g\right)\right],
  \qquad p=1,\ldots,r.
 \end{aligned}
 \label{eq:dcm-hankel-row}
\end{equation}
Because the same linear combination of doubles intermediates appears in every row, we define the projected amplitude vector $t_r$ as its negative. In terms of the DCM intermediates of Eq.~\eqref{eq:dcm-vector-recurrence}, its components are
\begin{equation}
 (t_r)_{ij}^{ab}=-\sum_{q=1}^{r}\zeta_{q+1}(ij\Vert ab)_q.
 \label{eq:dcm-amplitude-tensor}
\end{equation}
With this definition, the bracketed expression in Eq.~\eqref{eq:dcm-hankel-row} simplifies to $g+H_Dt_r$, and the $r$ Hankel rows become the orthogonality conditions
\begin{equation}
 (H_D^{p-1}g)^{\mathsf T}(g+H_Dt_r)=0,
 \qquad p=1,\ldots,r.
 \label{eq:power-projected-response}
\end{equation}

To identify the operator equation behind Eq.~\eqref{eq:power-projected-response}, consider linearized coupled-cluster doubles (LCCD).\cite{BartlettMusial2007,TaubeBartlett2009LCC} Let $\widehat T_2$ be the double-excitation operator with amplitudes $t_{ij}^{ab}$, which generates the doubles state
\begin{equation}
 \lvert t\rangle=\widehat T_2\lvert\Phi_0\rangle
 =\sum_{\substack{i<j\\a<b}}t_{ij}^{ab}\lvert\Phi_{ij}^{ab}\rangle.
 \label{eq:lccd-doubles-state}
\end{equation}
LCCD truncates the similarity-transformed Hamiltonian $e^{-\widehat T_2}\widehat H e^{\widehat T_2}$ at first order in $\widehat T_2$, keeping $\widehat H+[\widehat H,\widehat T_2]$. Projecting $(\widehat H+[\widehat H,\widehat T_2])\lvert\Phi_0\rangle=0$ onto the doubles space gives $g$ from the first term. For the commutator, the first term gives $P_D\widehat H\widehat T_2\lvert\Phi_0\rangle=P_D\widehat H P_D\lvert t\rangle$. In the second term, $\widehat T_2$ maps the reference component $E_0\lvert\Phi_0\rangle$ of $\widehat H\lvert\Phi_0\rangle$ to $E_0\lvert t\rangle$, while mapping excited components to higher excitations or zero. The doubles projection of the commutator therefore reduces to
\begin{equation}
 \begin{aligned}
 P_D[\widehat H,\widehat T_2]\lvert\Phi_0\rangle
 &=P_D\widehat H P_D\lvert t\rangle-E_0\lvert t\rangle\\
 &=P_D(\widehat H-E_0I)P_D\lvert t\rangle
 =H_D\lvert t\rangle,
 \end{aligned}
 \label{eq:lccd-commutator}
\end{equation}
which yields the linear LCCD amplitude equation
\begin{equation}
 g+H_Dt=0.
 \label{eq:lccd}
\end{equation}

Comparing Eqs.~\eqref{eq:power-projected-response} and \eqref{eq:lccd} shows that $g+H_Dt_r$ is precisely the LCCD residual evaluated at $t_r$. Here $t_r$ lies in the $r$-dimensional Krylov subspace $\mathcal K_r(H_D,g)=\mathrm{span}\{g,H_Dg,\ldots,H_D^{r-1}g\}$, and Eq.~\eqref{eq:power-projected-response} requires the LCCD residual to be orthogonal to every basis vector of $\mathcal K_r(H_D,g)$. These are the standard Galerkin conditions for solving Eq.~\eqref{eq:lccd} in $\mathcal K_r(H_D,g)$.\cite{GolubMeurant2010,Saad2003} Collecting the Krylov basis vectors as the columns of $V_r=(g,H_Dg,\ldots,H_D^{r-1}g)$, Eqs.~\eqref{eq:cmx} and \eqref{eq:dcm-amplitude-tensor} take the compact matrix form
\begin{equation}
 U=V_r^{\mathsf T}H_DV_r,\qquad c=V_r^{\mathsf T}g,\qquad
 t_r=-V_r\zeta.
 \label{eq:power-basis-coordinates}
\end{equation}
Substituting $t_r$ into the LCCD correlation energy expression $g^{\mathsf T}t$ reproduces the DCM($N$) correlation energy:
\begin{equation}
 \begin{aligned}
 g^{\mathsf T}t_r
 &=-\sum_{q=1}^{r}\zeta_{q+1}\,g^{\mathsf T}H_D^{q-1}g\\
 &=-c^{\mathsf T}\zeta
 =E_{\mathrm{DCM}(N)}-E_0.
 \end{aligned}
 \label{eq:projected-dcm-energy}
\end{equation}

This Krylov--Galerkin structure directly determines the high-order limit of DCM. Because $t_r\in\mathcal K_r(H_D,g)$, applying $H_D$ yields a residual $g+H_Dt_r$ that lies in $\mathcal K_{r+1}(H_D,g)$ while remaining orthogonal to $\mathcal K_r(H_D,g)$ by Eq.~\eqref{eq:power-projected-response}:
\[
 g+H_Dt_r\in\mathcal K_{r+1}(H_D,g),\qquad
 g+H_Dt_r\perp\mathcal K_r(H_D,g).
\]
In a finite orbital basis, the Krylov subspace must eventually close at some rank $r_\ast$ where $\mathcal K_{r_\ast+1}(H_D,g)=\mathcal K_{r_\ast}(H_D,g)$.\cite{GutknechtSchmelzer2009} If $H_D$ is invertible on this invariant subspace, the projected residual both belongs to $\mathcal K_{r_\ast}(H_D,g)$ and is orthogonal to it, so it must vanish identically. Thus, $t_{r_\ast}$ solves the full LCCD equation $g+H_Dt_{r_\ast}=0$, and the DCM sequence recovers the fixed-reference LCCD energy:
\begin{equation}
 E_{\mathrm{DCM}(r_\ast+1)}=E_{\mathrm{LCCD}}.
 \label{eq:lccd-endpoint}
\end{equation}
Beyond closure, additional power vectors become linearly dependent; singular cases are analyzed in the supplementary material.

For completeness, expanding Eq.~\eqref{eq:lccd} via Wick contractions in orbitals that diagonalize the occupied and virtual Fock blocks separately gives\cite{GanoeHeadGordon2023,CarterFenk2025LinLCCD}
\begin{align}
 0={}&g_{ij}^{ab}-\Delta_{ij}^{ab}t_{ij}^{ab}
 +\frac12\sum_{cd}\langle cd\Vert ab\rangle t_{ij}^{cd}
 \nonumber\\
 &+\frac12\sum_{kl}\langle kl\Vert ij\rangle t_{kl}^{ab}
 +\mathcal P_{ij}\mathcal P_{ab}
  \sum_{kc}\langle kb\Vert jc\rangle t_{ik}^{ca},
 \label{eq:dcm-operator}
\end{align}
where $i,j,k,l$ and $a,b,c,d$ label occupied and virtual spin orbitals, respectively, and $t_{ij}^{ab}$ is antisymmetrized over all index orderings. Here $\Delta_{ij}^{ab}=\epsilon_i+\epsilon_j-\epsilon_a-\epsilon_b$ is the orbital-energy difference built from spin-orbital Fock eigenvalues $\epsilon$, and $\mathcal P_{ij}$ and $\mathcal P_{ab}$ are antisymmetrizers that subtract the index-exchanged terms. The terms linear in $t$ correspond to the exact same tensor contractions used in the DCM recurrence, with $t$ in place of the intermediate tensor.

\subsection{Chebyshev-moment representation}
\label{sec:chebyshev}

In the power basis $V_r$, repeated applications of $H_D$ cause the Krylov vectors to grow rapidly in norm and align along the dominant eigenvectors, making the Hankel matrix $U$ severely ill-conditioned. Because the Galerkin solution in Eq.~\eqref{eq:power-basis-coordinates} depends only on the subspace $\mathcal K_r(H_D,g)$ and not on the choice of basis, we can replace the monomials with first-kind Chebyshev polynomials $T_n(x)$, which remain bounded on $[-1,1]$.\cite{Weisse2006KPM} Let $\lambda_-$ and $\lambda_+$ be estimates of the smallest and largest eigenvalues of $H_D$. We shift and scale $H_D$ to map $[\lambda_-,\lambda_+]$ onto $[-1,1]$:
\begin{equation}
 H_D^{(\mathrm{Ch})}=\frac{H_D-\bar\lambda I}{\gamma},
 \label{eq:chebyshev-scaled-operator}
\end{equation}
where $I$ acts in the doubles space, and $\bar\lambda$ and $\gamma$ are the midpoint and half-width of the interval,
\begin{equation}
 \bar\lambda=\frac{\lambda_++\lambda_-}{2},\qquad
 \gamma=\frac{\lambda_+-\lambda_-}{2}>0.
 \label{eq:chebyshev-shift-scale}
\end{equation}
For the molecular calculations below, we estimate the spectral endpoints directly from the orbital-energy differences of Eq.~\eqref{eq:dcm-operator}:
\begin{equation}
 \lambda_-=0,\qquad
 \lambda_+=1.1\max_{ijab}|\Delta_{ij}^{ab}|.
 \label{eq:chebyshev-interval}
\end{equation}

The Chebyshev doubles vectors $w_n=T_n(H_D^{(\mathrm{Ch})})g$ are generated by the three-term recurrence
\begin{equation}
 w_0=g,\qquad w_1=H_D^{(\mathrm{Ch})}g,\qquad
 w_{n+1}=2H_D^{(\mathrm{Ch})}w_n-w_{n-1},\qquad n\geq1,
 \label{eq:chebyshev-recurrence}
\end{equation}
and their contractions with $g$ define the scalar Chebyshev moments $m_n=g^{\mathsf T}w_n$. At DCM order $N$ ($r=N-1$), we collect the first $r$ vectors into $W_r=(w_0,\ldots,w_{r-1})$. Because each $w_n$ is a degree-$n$ polynomial in $H_D$ applied to $g$, $W_r$ and $V_r$ span the same Krylov subspace and satisfy $W_r=V_rS$ for an invertible change-of-basis matrix $S$. Projecting $H_D$ and $g$ onto $W_r$ transforms Eq.~\eqref{eq:power-basis-coordinates} into
\begin{equation}
 \begin{aligned}
 U^{(\mathrm{Ch})}&=W_r^{\mathsf T}H_DW_r=S^{\mathsf T}US,\\
 c^{(\mathrm{Ch})}&=W_r^{\mathsf T}g=S^{\mathsf T}c.
 \end{aligned}
 \label{eq:chebyshev-projection}
\end{equation}
Solving $U^{(\mathrm{Ch})}\zeta^{(\mathrm{Ch})}=c^{(\mathrm{Ch})}$ gives $\zeta^{(\mathrm{Ch})}=S^{-1}\zeta$. In exact arithmetic, the Chebyshev and power bases therefore yield the same projected amplitudes and energy:
\begin{equation}
 \begin{aligned}
 t_r&=-W_r\zeta^{(\mathrm{Ch})}=-V_r\zeta,\\
 E_N^{(\mathrm{Ch})}&=E_0-\bigl(c^{(\mathrm{Ch})}\bigr)^{\mathsf T}\zeta^{(\mathrm{Ch})}
 =E_{\mathrm{DCM}(N)}.
 \end{aligned}
 \label{eq:chebyshev-energy}
\end{equation}

To avoid storing all $r$ basis vectors $W_r$ in memory, we assemble both $c^{(\mathrm{Ch})}$ and $U^{(\mathrm{Ch})}$ solely from the scalar moments $m_n$. The right-hand side is simply $c_p^{(\mathrm{Ch})}=w_p^{\mathsf T}g=m_p$. For the matrix entries, the Chebyshev product identity $T_p(x)T_q(x)=[T_{p+q}(x)+T_{|p-q|}(x)]/2$ and the symmetry of $T_p(H_D^{(\mathrm{Ch})})$ express any vector overlap in terms of scalar moments:\cite{Weisse2006KPM}
\begin{equation}
 w_p^{\mathsf T}w_q
 =g^{\mathsf T}T_p(H_D^{(\mathrm{Ch})})T_q(H_D^{(\mathrm{Ch})})g
 =\tfrac12\left(m_{p+q}+m_{|p-q|}\right).
 \label{eq:chebyshev-overlap}
\end{equation}
Using $H_D=\bar\lambda I+\gamma H_D^{(\mathrm{Ch})}$ together with the recurrence in Eq.~\eqref{eq:chebyshev-recurrence} for $H_D^{(\mathrm{Ch})}w_q$ then gives
\begin{equation}
 U_{pq}^{(\mathrm{Ch})}=w_p^{\mathsf T}H_Dw_q
 =\bar\lambda w_p^{\mathsf T}w_q
   +\frac{\gamma}{2}\left(w_p^{\mathsf T}w_{q+1}+w_p^{\mathsf T}w_{|q-1|}\right),
 \label{eq:chebyshev-assembly}
\end{equation}
where $p,q=0,\ldots,r-1$ label polynomial degrees (at $q=0$, the two terms in parentheses coincide because $H_D^{(\mathrm{Ch})}w_0=w_1$). Substituting Eq.~\eqref{eq:chebyshev-overlap} into Eq.~\eqref{eq:chebyshev-assembly} shows that assembling $U^{(\mathrm{Ch})}$ requires only scalar moments through $m_{2r-1}$.

Equation~\eqref{eq:chebyshev-overlap} also halves the number of operator applications needed to obtain those moments. Setting $p=q$ or $p=q+1$ gives $m_{2q}=2w_q^{\mathsf T}w_q-m_0$ and $m_{2q+1}=2w_q^{\mathsf T}w_{q+1}-m_1$. This product route generates all moments through $m_{2r-1}$ from vectors up to $w_r$ at a cost of $r$ applications of $H_D$ (matching the cost of power moments), whereas direct contractions $m_n=g^{\mathsf T}w_n$ through degree $2r-1$ would require $2r-1$ applications. Like the power recurrence, the Chebyshev recurrence stores only a few doubles vectors at a time. Even though Chebyshev scaling keeps the vector norms bounded when the relevant spectrum lies in $[\lambda_-,\lambda_+]$, the basis vectors are not orthogonal and can still become nearly parallel at high order, leaving $U^{(\mathrm{Ch})}$ ill-conditioned.

\subsection{Lanczos evaluation of the projected LCCD equation}
\label{sec:lanczos}

Whereas the Chebyshev formulation remains a moment method that assembles a dense projected matrix from scalar moments, the Lanczos algorithm takes a different route. Instead of forming moments explicitly, Lanczos builds an orthonormal basis of $\mathcal K_r(H_D,g)$ directly from $H_D$ and $g$.\cite{Lanczos1950,GolubMeurant2010} This orthonormal representation provides a direct tridiagonal solver for the projected LCCD equation while implicitly encoding all DCM moments through $\mu_{2N-1}^D$.

For nonzero $g$, the Lanczos recurrence starts from the normalized vector $q_1=g/\lVert g\rVert$ and generates successive basis vectors through
\begin{equation}
 \begin{aligned}
 \alpha_j&=q_j^{\mathsf T}H_Dq_j,\\
 u_j&=H_Dq_j-\alpha_jq_j-\beta_{j-1}q_{j-1},\\
 \beta_j&=\lVert u_j\rVert,\qquad q_{j+1}=u_j/\beta_j,
 \end{aligned}
 \label{eq:lanczos-steps}
\end{equation}
with $q_0=0$ and $\beta_0=0$. At step $j$, subtracting $\alpha_j q_j+\beta_{j-1}q_{j-1}$ orthogonalizes $H_Dq_j$ against the current and previous basis vectors, while $\beta_j$ measures the norm of the remaining component along the new direction $q_{j+1}$. Because $H_D$ is symmetric, this three-term recurrence guarantees orthogonality to all earlier vectors in exact arithmetic and terminates at $\beta_j=0$ when the Krylov subspace closes. In finite-precision arithmetic, however, roundoff gradually degrades this orthogonality; to maintain an orthonormal basis, we explicitly reorthogonalize $u_j$ against all previous basis vectors before computing $\beta_j$ and normalizing.\cite{Paige1976LanczosError,Simon1984LanczosReorthogonalization,Greenbaum1989Lanczos}

At DCM order $N$ ($r=N-1$), the first $r$ Lanczos vectors form the orthonormal basis $Q_r=(q_1,\ldots,q_r)$, which spans the same Krylov subspace $\mathcal K_r(H_D,g)$ as $V_r$ and $W_r$. Rearranging Eq.~\eqref{eq:lanczos-steps} as $H_Dq_j=\beta_{j-1}q_{j-1}+\alpha_j q_j+\beta_j q_{j+1}$ and using the orthonormality of $\{q_j\}$ shows that projecting $H_D$ onto $Q_r$ yields a symmetric tridiagonal matrix:
\begin{equation}
 U^{(\mathrm{L})}=Q_r^{\mathsf T}H_DQ_r
 =\begin{bmatrix}
 \alpha_1 & \beta_1 & & \\
 \beta_1 & \alpha_2 & \ddots & \\
 & \ddots & \ddots & \beta_{r-1}\\
 & & \beta_{r-1} & \alpha_r
 \end{bmatrix}.
 \label{eq:lanczos-relation}
\end{equation}

In this orthonormal basis, solving the projected LCCD equation reduces to a direct tridiagonal solve. Because $q_1=g/\lVert g\rVert$ is orthogonal to $q_2,\ldots,q_r$, projecting $g$ onto $Q_r$ gives $c^{(\mathrm{L})}=Q_r^{\mathsf T}g=\lVert g\rVert e_1$, where $e_1$ is the first coordinate unit vector. Writing the projected LCCD amplitudes as $t_r=-Q_r\zeta^{(\mathrm{L})}$ and imposing the Galerkin condition $Q_r^{\mathsf T}(g+H_Dt_r)=0$ then gives
\begin{equation}
 \begin{aligned}
 0&=Q_r^{\mathsf T}(g+H_Dt_r)\\
  &=c^{(\mathrm{L})}-U^{(\mathrm{L})}\zeta^{(\mathrm{L})},
 \qquad c^{(\mathrm{L})}=\lVert g\rVert e_1.
 \end{aligned}
 \label{eq:lanczos-projected-residual}
\end{equation}
The projected LCCD amplitudes follow directly from the $r\times r$ tridiagonal system
\begin{equation}
 U^{(\mathrm{L})}\zeta^{(\mathrm{L})}=c^{(\mathrm{L})},
 \qquad t_r=-Q_r\zeta^{(\mathrm{L})},
 \label{eq:raw-lanczos-response}
\end{equation}
and because $g$ couples only to $q_1$, the correlation energy depends solely on the first component of $\zeta^{(\mathrm{L})}$:
\begin{equation}
 \begin{aligned}
 E_N^{(\mathrm{L})}&=E_0+g^{\mathsf T}t_r
 =E_0-\bigl(c^{(\mathrm{L})}\bigr)^{\mathsf T}\zeta^{(\mathrm{L})}\\
 &=E_0-\lVert g\rVert\,\zeta^{(\mathrm{L})}_1.
 \end{aligned}
 \label{eq:finite-equivalence}
\end{equation}
Since the Hankel and Lanczos formulations impose the same Galerkin condition on $\mathcal K_r(H_D,g)$, they yield identical projected amplitudes and energies ($E_N^{(\mathrm{L})}=E_{\mathrm{DCM}(N)}$) in exact arithmetic.

To see how this moment-free tridiagonal system connects back to the DCM moments, note that for any power $m\leq r-1$, the vector $H_D^m g$ lies inside $\mathcal K_r(H_D,g)$, where repeated actions of $H_D$ are represented exactly by powers of $U^{(\mathrm{L})}$, namely $Q_r^{\mathsf T}H_D^m g=\lVert g\rVert\bigl(U^{(\mathrm{L})}\bigr)^m e_1$. Splitting $H_D^k$ in $\mu_{k+2}^D=g^{\mathsf T}H_D^kg$ into $(H_D^mg)^{\mathsf T}(H_D^mg)$ for even $k=2m$ or $(H_D^mg)^{\mathsf T}H_D(H_D^mg)$ for odd $k=2m+1$ (with $m\leq r-1$) yields the Lanczos moment-matching identity\cite{GolubMeurant2010}
\begin{equation}
 \mu_{k+2}^D=g^{\mathsf T}H_D^kg
 =\lVert g\rVert^2 e_1^{\mathsf T}
   \bigl(U^{(\mathrm{L})}\bigr)^ke_1,\qquad 0\leq k\leq 2r-1.
 \label{eq:lanczos-moment-matching}
\end{equation}
Thus, whereas the $(1,1)$ entry of the inverse matrix $\bigl(U^{(\mathrm{L})}\bigr)^{-1}$ determines the projected LCCD correlation energy in Eq.~\eqref{eq:finite-equivalence}, the $(1,1)$ entries of the positive powers $\bigl(U^{(\mathrm{L})}\bigr)^k$ reproduce every doubles connected moment up to $\mu_{2r+1}^D=\mu_{2N-1}^D$, the highest moment entering the order-$N$ Hankel system. In Section~4.1, we also use Eq.~\eqref{eq:lanczos-moment-matching} to generate controlled moments from a fixed tridiagonal matrix $U^{(\mathrm{L})}$ when separating moment-generation errors from Hankel-solve errors.

In floating-point arithmetic, solving Eq.~\eqref{eq:raw-lanczos-response} directly with $U^{(\mathrm{L})}$ bypasses both explicit moment generation and the ill-conditioned Hankel matrix. Advancing the rank by one requires a single application of $H_D$, reorthogonalization, and a negligible $r\times r$ tridiagonal solve. The trade-off relative to the short power and Chebyshev recurrences is memory: full reorthogonalization stores all $r$ doubles basis vectors $Q_r$ rather than $\mathcal O(1)$ vectors. Table~\ref{tab:representations} summarizes the three algebraically equivalent representations of the rank-$r$ projected LCCD equation.

\begin{table}[!htbp]
 \centering
 \small
 \setlength{\tabcolsep}{4.5pt}
 \caption{Comparison of the three algebraically equivalent representations of the rank-$r$ ($r=N-1$) projected LCCD equation in $\mathcal K_r(H_D,g)$.}
 \label{tab:representations}
 \begin{tabular}{@{}lllll@{}}
 \toprule
 Representation & Basis & Projected matrix & Right-hand side & Doubles-vector storage \\
 \midrule
 Power moments & $V_r=(g,\ldots,H_D^{r-1}g)$ & $U$ (Hankel) & $c_p=\mu_{p+1}^D$ & $\mathcal O(1)$ (short recurrence) \\
 Chebyshev moments & $W_r=(w_0,\ldots,w_{r-1})$ & $U^{(\mathrm{Ch})}$ (dense) & $c_p^{(\mathrm{Ch})}=m_p$ & $\mathcal O(1)$ (short recurrence) \\
 Reorthogonalized Lanczos & $Q_r=(q_1,\ldots,q_r)$ & $U^{(\mathrm{L})}$ (tridiagonal) & $c^{(\mathrm{L})}=\lVert g\rVert e_1$ & $\mathcal O(r)$ (full basis) \\
 \bottomrule
 \end{tabular}
\end{table}

\subsection{Preconditioning the projected response}
\label{sec:preconditioning}

In the unpreconditioned DCM recurrence, $H_D$ contains the orbital-energy differences $|\Delta_{ij}^{ab}|$ of Eq.~\eqref{eq:dcm-operator}. These differences span a wide range, so the unpreconditioned Krylov subspace $\mathcal K_r(H_D,g)$ can require many applications of $H_D$ to approach the LCCD limit. Viewing DCM as a Krylov projection of $H_Dt=-g$ suggests accelerating convergence by rescaling the doubles equation with a positive diagonal preconditioner $M$, as is standard in coupled-cluster solvers.\cite{PurvisBartlett1981RLE,Yang2020NewtonKrylovCC} Specifically, we compare orbital-denominator ($\Delta$) and Epstein--Nesbet (EN) diagonal preconditioners,\cite{Epstein1926,Nesbet1955} whose entries for each independent double excitation $\xi$ are
\begin{equation}
 M_{\xi\xi}^{(\Delta)}
 =\max\!\left(|\Delta_\xi|,\varepsilon\right),\qquad
 M_{\xi\xi}^{(\mathrm{EN})}
 =\max\!\left(|(H_D)_{\xi\xi}|,\varepsilon\right),
 \label{eq:absolute-en}
\end{equation}
where $\Delta_\xi$ is the orbital-energy denominator, $(H_D)_{\xi\xi}$ further includes the diagonal two-electron contributions to $H_D$, and $\varepsilon>0$ is a small positivity floor. To preserve symmetry of the doubles operator, we apply two-sided diagonal scaling by substituting $t=M^{-1/2}t^{(M)}$ into $H_Dt=-g$ and multiplying from the left by $M^{-1/2}$:\cite{Benzi2002}
\begin{equation}
 \begin{gathered}
 H_D^{(M)}t^{(M)}=-g^{(M)},\\
 H_D^{(M)}=M^{-1/2}H_DM^{-1/2},\qquad g^{(M)}=M^{-1/2}g,
 \end{gathered}
 \label{eq:whitening}
\end{equation}
where the superscript $(M)$ denotes preconditioned quantities. The original amplitudes are recovered via $t=M^{-1/2}t^{(M)}$, and the correlation energy is preserved as
\begin{equation}
 E=E_0+(g^{(M)})^{\mathsf T}t^{(M)}.
 \label{eq:preconditioned-energy}
\end{equation}

Because $H_D^{(M)}$ remains symmetric, applying the Lanczos recurrence of Section~\ref{sec:lanczos} to $H_D^{(M)}$ starting from $g^{(M)}/\lVert g^{(M)}\rVert$ generates an orthonormal basis $Q_r^{(M)}$ for the preconditioned Krylov subspace $\mathcal K_r(H_D^{(M)},g^{(M)})$. Each application of $H_D^{(M)}$ requires one action of $H_D$ and two diagonal scalings. Writing $t_r^{(M)}=-Q_r^{(M)}\zeta^{(\mathrm{L},M)}$, the projected LCCD equation in this subspace takes the same tridiagonal form as Eq.~\eqref{eq:lanczos-projected-residual}:
\begin{equation}
 \begin{aligned}
 0&=(Q_r^{(M)})^{\mathsf T}\bigl(g^{(M)}+H_D^{(M)}t_r^{(M)}\bigr)\\
  &=\lVert g^{(M)}\rVert e_1
   -(Q_r^{(M)})^{\mathsf T}H_D^{(M)}Q_r^{(M)}\zeta^{(\mathrm{L},M)}.
 \end{aligned}
 \label{eq:preconditioned-lanczos-projection}
\end{equation}
In the original doubles coordinates, preconditioning replaces $\mathcal K_r(H_D,g)$ with the transformed trial subspace $M^{-1/2}\mathcal K_r(H_D^{(M)},g^{(M)})$. Consequently, preconditioning modifies the finite-order approximations (which we continue to label by order $N=r+1$ for direct comparison with unpreconditioned DCM), while converging to the exact same fixed-reference LCCD solution $H_Dt=-g$ once the subspace closes.

Finally, this Galerkin formulation establishes a direct link to the conjugate-gradient (CG) method.\cite{HestenesStiefel1952,Saad2003} When $H_D^{(M)}$ is positive definite on $\mathcal K_r(H_D^{(M)},g^{(M)})$, the $r$th iterate of CG applied to Eq.~\eqref{eq:whitening} from the initial guess $t_0^{(M)}=0$ (which is equivalent to standard preconditioned CG on $H_Dt=-g$ with preconditioner $M$)\cite{Benzi2002} is uniquely defined by the identical Galerkin conditions:
\begin{equation}
 t_r^{(M,\mathrm{CG})}\in\mathcal K_r(H_D^{(M)},g^{(M)}),\qquad
 g^{(M)}+H_D^{(M)}t_r^{(M,\mathrm{CG})}\perp\mathcal K_r(H_D^{(M)},g^{(M)}).
 \label{eq:cg-galerkin}
\end{equation}
In exact arithmetic, rank-$r$ Lanczos and iteration $r$ of preconditioned CG (corresponding to order $N=r+1$) therefore produce identical projected amplitudes $t_r=M^{-1/2}t_r^{(M)}$ and energies, including in the unpreconditioned case $M=I$. Whereas full-reorthogonalization Lanczos explicitly forms the tridiagonal matrix and guards against loss of orthogonality at the cost of storing $Q_r^{(M)}$, CG generates the same projected LCCD sequence using a short recurrence that stores only a few doubles vectors.\cite{WormerVisserPaldus1982CG}

\section{Computational Details}

All calculations used the cc-pVDZ basis set\cite{Dunning1989,WoonDunning1993,Prascher2011} across the 55-species G1 benchmark set, which contains 37 closed-shell molecules and 18 open-shell radicals. All-electron calculations (Psi4 1.11)\cite{Psi4_2020} were used for the representation stability tests, the benchmark accuracy comparisons against published all-electron adaptive sampling configuration interaction with second-order perturbative correction (ASCI+PT2) energies,\cite{Tubman2020ASCI} and the fragment additivity tests. Frozen-core calculations (Psi4 1.10)\cite{Psi4_2020} were used for the preconditioning and solver-convergence benchmarks.

Closed-shell species used restricted Hartree--Fock (RHF) references, while open-shell radicals used semicanonical restricted open-shell Hartree--Fock (ROHF) references.\cite{WattsGaussBartlett1993ROHF,SmithKingCrawford2005ROHF} In the all-electron accuracy benchmark, we also evaluated orbital-optimized MP2 (OOMP2) reference determinants.\cite{Bozkaya2011OMP2} For both HF and OOMP2 references, the Fock matrix was rebuilt from the occupied-orbital density, and its occupied and virtual blocks were diagonalized separately. The resulting semicanonical orbitals were held fixed during the DCM and LCCD calculations, with $E_0$ defined as the expectation value of the fixed reference determinant. Standard RHF- and ROHF-based coupled-cluster singles and doubles (CCSD)\cite{PurvisBartlett1982CCSD} and CCSD with perturbative triples [CCSD(T)]\cite{Raghavachari1989CCSDT} energies are also reported for comparison.

Actions of the doubles operator $H_D$ were evaluated through tensor contractions. Power moments and Chebyshev moments (using both the direct recurrence and the product identity) were generated in double-precision (binary64) arithmetic. To handle ill-conditioning in the power- and Chebyshev-moment linear systems, we solved the projected equations using both direct linear solvers and singular-value-decomposition (SVD) least squares,\cite{Higham2002} applying a relative singular-value cutoff of $r\epsilon_{64}$ (where $r=N-1$ is the matrix dimension and $\epsilon_{64}=2^{-52}$ is binary64 machine epsilon). All Lanczos calculations used full reorthogonalization at every step. To separate roundoff errors in moment generation from those in the Hankel solve, we also performed precision tests on an archived F$_2$ tridiagonal Lanczos matrix in both binary64 and 120-decimal-digit arithmetic.

Convergence toward the LCCD limit was quantified by the energy error $|E-E_{\mathrm{LCCD}}|$ and the relative amplitude residual $\lVert g+H_Dt\rVert/\lVert g\rVert$. For each system and reference determinant, the reference energy $E_{\mathrm{LCCD}}$ was converged independently to a relative residual below $10^{-10}$, and closed-shell frozen-core values were cross-checked against native Psi4 LCCD. In the preconditioning benchmarks, we also compared Lanczos and CG against direct inversion in the iterative subspace (DIIS).\cite{Pulay1980,Pulay1982,ScuseriaLeeSchaefer1986DIIS} For all iterative trajectories, the required number of $H_D$ applications was defined as the first step from which the energy error or residual remained within the target threshold for all subsequent steps. Molecular geometries, electronic states, and detailed solver and precision settings are provided in the supplementary material.

\section{Results and Discussion}

\subsection{Numerical stability of the DCM representations}

\begin{figure}[!t]
 \centering
 \includegraphics[width=\textwidth]{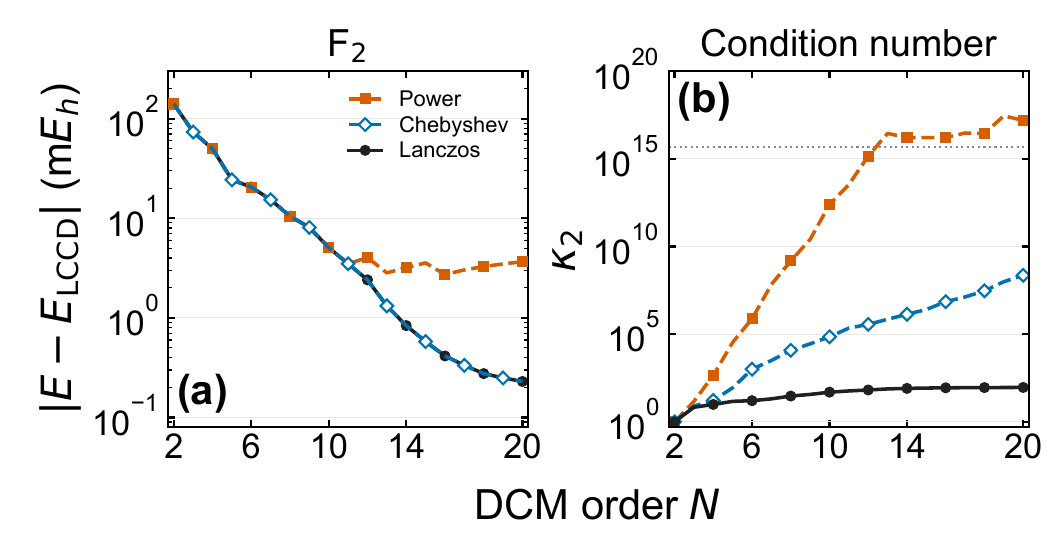}
 \caption{Numerical stability of three DCM representations for F$_2$/RHF in all-electron cc-pVDZ calculations. (a) Absolute energy differences from independently converged LCCD for power moments, Chebyshev moments, and fully reorthogonalized Lanczos. (b) Two-norm condition numbers $\kappa_2=\sigma_{\max}/\sigma_{\min}$ of the corresponding projected matrices assembled from binary64 data, where $\sigma_{\max}$ and $\sigma_{\min}$ are the largest and smallest singular values. The dotted line marks the inverse binary64 machine epsilon. Chebyshev moments use the product identity, and both moment formulations use the same relative SVD cutoff. Energies are reported in millihartrees (m$E_h$).}
 \label{fig:f2-stability}
\end{figure}

Although power moments, Chebyshev moments, and Lanczos evaluate the same projected response in exact arithmetic, their behavior in double-precision (binary64) arithmetic differs sharply at high order. Figure~\ref{fig:f2-stability}a compares their energy convergence toward the independently converged LCCD limit for all-electron F$_2$/RHF. At low orders ($N\leq11$), all three representations yield nearly identical energies. From $N=12$ onward, however, the power-moment error stalls and fluctuates between $2$ and $4$~m$E_h$, whereas the Chebyshev and Lanczos errors continue to decrease monotonically, agreeing with each other to within $1.1\times10^{-12}E_h$ at every order shown.

The origin of this breakdown is shown by the two-norm condition numbers $\kappa_2=\sigma_{\max}/\sigma_{\min}$ of the projected matrices in Figure~\ref{fig:f2-stability}b, where $\sigma_{\max}$ and $\sigma_{\min}$ are the largest and smallest singular values. Even though the power vectors in Figure~\ref{fig:f2-stability} are generated with the rescaled operator $sH_D$ ($s=1.1/\max_{ijab}|\Delta_{ij}^{ab}|$, following the original DCM scaling), they rapidly align along dominant eigendirections, causing $\kappa_2$ of the Hankel matrix to grow rapidly with $N$. At $N=12$, the Hankel condition number crosses the binary64 threshold $1/(r\epsilon_{64})$, triggering the SVD cutoff to discard one of the 11 singular directions and producing the onset of energy fluctuations in Figure~\ref{fig:f2-stability}a. By contrast, Chebyshev polynomial scaling gives smaller condition numbers across the same range, and the orthonormal Lanczos basis yields a well-conditioned tridiagonal matrix whose $\kappa_2$ remains below $10^2$ through $N=20$.

To determine whether the power-moment plateau comes from roundoff during moment generation or during the subsequent Hankel solve, we performed controlled precision tests on a fixed frozen-core F$_2$ tridiagonal Lanczos matrix using binary64 and 120-decimal-digit arithmetic (see the supplementary material for full trajectories). Generating power moments in binary64 via Eq.~\eqref{eq:lanczos-moment-matching} and solving the resulting Hankel system in 120-digit arithmetic still leaves energy deviations of $0.52$ and $60.3~\mu E_h$ from the exact same-order projected reference at $N=12$ and $25$, respectively. Conversely, generating exact moments in 120-digit arithmetic and rounding the assembled Hankel system to binary64 before applying the SVD solve yields deviations of $77.7$ and $152.8~\mu E_h$ at the same orders. Only when both moment generation and the Hankel solve are carried out in 120-digit arithmetic does the CMX formula recover the direct tridiagonal solve (within $10^{-90}E_h$). Thus, floating-point roundoff corrupts both stages independently: an arbitrary-precision linear solver cannot recover information already lost in double-precision power moments, making a change of basis essential.

\begin{figure}[!t]
 \centering
 \includegraphics[width=\textwidth]{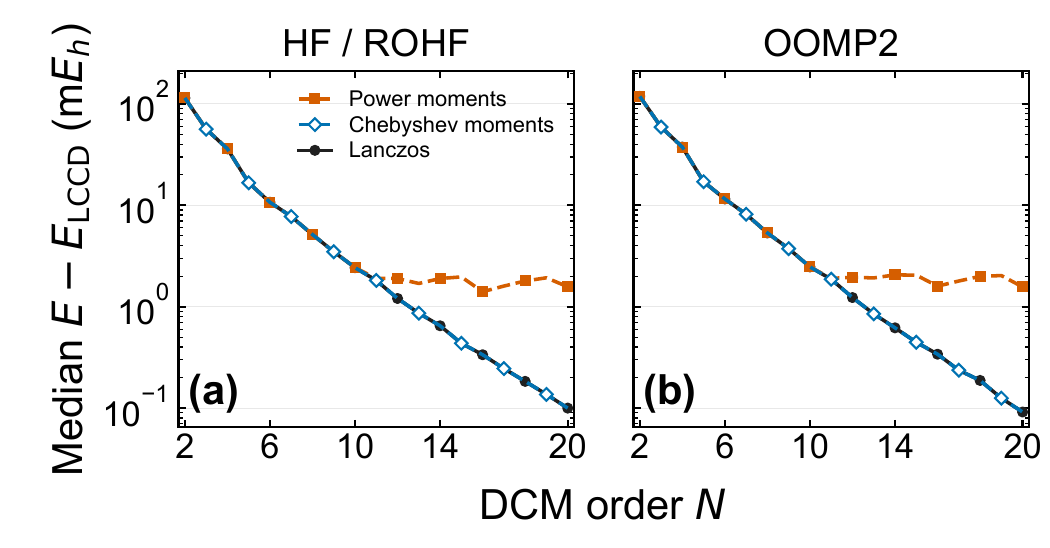}
 \caption{Convergence to LCCD across 55 species in all-electron cc-pVDZ calculations. At each DCM order $N$, the curves show the median of $E-E_{\mathrm{LCCD}}$ across species for power moments, Chebyshev moments, and Lanczos. The reference determinants are (a) HF or ROHF and (b) OOMP2. Each comparison uses the independently converged LCCD energy for the same determinant. All energy differences at the displayed orders are positive.}
 \label{fig:lccd-convergence}
\end{figure}

This stability pattern holds across all 55 G1 species for both HF/ROHF and OOMP2 reference determinants (Figure~\ref{fig:lccd-convergence}). For both orbital sets, the median energy difference $E-E_{\mathrm{LCCD}}$ of the power-moment sequence levels off near $1.5$--$2$~m$E_h$ beyond $N\approx11$, whereas the Chebyshev and Lanczos median curves overlap closely and continue to fall below $0.1$~m$E_h$ at $N=20$. In a few high-order cases, the non-orthogonal Chebyshev product route can still accumulate small numerical deviations: for example, in OOMP2 CH$_3$Cl at $N=20$, it differs from the same-order Lanczos energy by $-0.139$~m$E_h$. Although this downward shift brings the energy closer to the LCCD limit, its relative amplitude residual is four times larger than that of Lanczos ($0.340$ versus $0.0815$; see the supplementary material). Because fully reorthogonalized Lanczos remains well-conditioned across all 110 references, we use it to evaluate finite-order DCM in the benchmark comparisons below.

\subsection{Benchmark accuracy and finite-order effects}

With numerical ill-conditioning removed by the Lanczos formulation, we can separate the accuracy of the LCCD limit from the effects of reference orbitals, finite-order truncation, and power-moment roundoff. Table~\ref{tab:public-asci-g1-55} summarizes the all-electron cc-pVDZ error statistics across all 55 G1 species relative to the published ASCI+PT2 benchmark energies $E_{\mathrm B}$.\cite{Tubman2020ASCI}

\begin{table}[!htbp]
  \centering
  \small
  \caption{All-electron cc-pVDZ error statistics (m$E_h$) relative to the published ASCI+PT2 energies\cite{Tubman2020ASCI} for all 55 species. RMSD and MAE denote the root-mean-square deviation and mean absolute error, respectively. DCM(13) and DCM(20) use fully reorthogonalized Lanczos. HF denotes RHF or ROHF as appropriate. OOMP2 denotes the fixed optimized determinant. DCM and LCCD use density-rebuilt physical Fock matrices. CCSD and CCSD(T) use RHF or ROHF references.}
  \label{tab:public-asci-g1-55}
  \setlength{\tabcolsep}{4.0pt}
  \begin{tabular}{@{}lrrr@{}}
    \toprule
    Method & RMSD & MAE & Max. absolute error \\
    \midrule
    HF--LCCD & 6.427 & 4.373 & 17.992 \\
    HF--DCM(13) & 8.424 & 5.863 & 27.218 \\
    HF--DCM(20) & 6.805 & 4.639 & 20.025 \\
    OOMP2--LCCD & 4.081 & 2.641 & 16.210 \\
    OOMP2--DCM(13) & 6.210 & 3.716 & 27.712 \\
    OOMP2--DCM(20) & 4.506 & 2.835 & 19.418 \\
    CCSD & 9.886 & 8.038 & 25.100 \\
    CCSD(T) & 1.300 & 1.090 & 2.686 \\
    \bottomrule
  \end{tabular}
\end{table}

Comparing the converged LCCD limits in Table~\ref{tab:public-asci-g1-55} shows that both the LCCD model and orbital optimization contribute to the accuracy previously reported for DCM. Even on HF/ROHF orbitals, HF--LCCD has a smaller RMSD and MAE than standard HF-based CCSD. Replacing HF orbitals with fixed OOMP2 orbitals lowers the LCCD errors further, yielding a smaller absolute error than HF--CCSD for 52 of the 55 species, while CCSD(T) remains the most accurate method in the table.

For a fixed set of orbitals, however, the aggregate RMSD, MAE, and maximum absolute error are all larger at DCM(13) and DCM(20) than at converged LCCD, and all three metrics decrease from $N=13$ to $N=20$ as the sequence approaches LCCD. On OOMP2 orbitals, finite-order DCM still gives a smaller absolute error than LCCD for 24 of the 55 species at $N=13$ and 28 species at $N=20$. In every one of these species, OOMP2--LCCD lies below the benchmark, so the upward finite-order shift cancels part of the error. This systematic upward shift follows from the Galerkin condition in Eq.~\eqref{eq:power-projected-response}: the finite-order energy shift relative to LCCD is the quadratic form
\[
 E_{\mathrm{DCM}(N)}-E_{\mathrm{LCCD}}=(t_r-t)^{\mathsf T}H_D(t_r-t),
\]
which is nonnegative whenever $H_D$ is positive definite on the Krylov subspace (see the supplementary material for the derivation). Across all 55 species and both orbital sets, the stable Lanczos energies at $N=13$ and $N=20$ indeed lie above their corresponding LCCD limits.

\begin{figure}[!t]
  \centering
  \includegraphics[width=\textwidth]{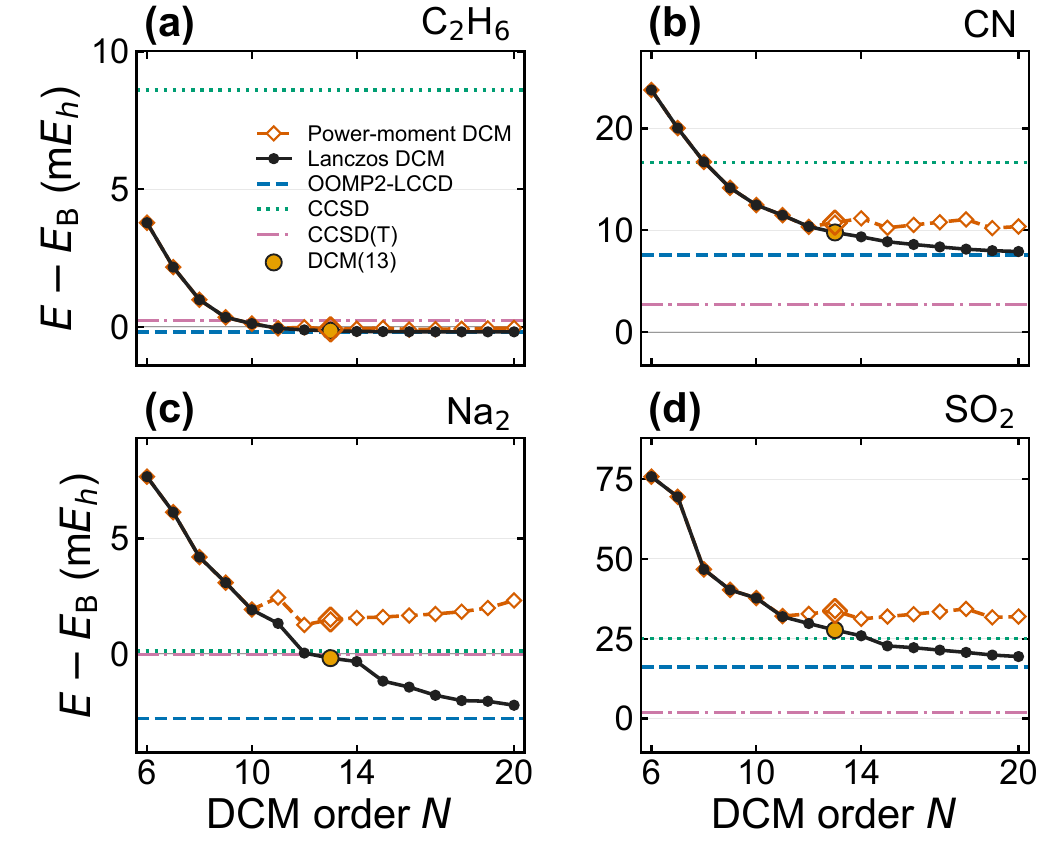}
  \caption{Finite-order DCM accuracy in all-electron cc-pVDZ calculations for four fixed OOMP2 determinants. The signed error $E-E_{\mathrm B}$ compares the calculated total energy $E$ with the ASCI+PT2 benchmark energy $E_{\mathrm B}$. Solid black circles show fully reorthogonalized Lanczos, and dashed orange open diamonds show the power-moment formulation. Both use the same determinant and doubles operator for each system. The power-moment curves propagate with $H_D$ and rescale the scalar moments before solving with the relative SVD cutoff $(N-1)\epsilon_{64}$. Gold circles and enlarged open diamonds mark $N=13$. Horizontal lines show OOMP2--LCCD, CCSD, and CCSD(T); the gray zero line is ASCI+PT2. Colors and symbols follow the common legend in panel (a). The four systems illustrate distinct finite-order behaviors.}
  \label{fig:public-asci-order-trajectories}
\end{figure}

Whether this positive finite-order shift increases or decreases the error relative to the external benchmark $E_{\mathrm B}$ depends on the sign of the underlying LCCD error. The four OOMP2 trajectories in Figure~\ref{fig:public-asci-order-trajectories} illustrate the resulting behaviors. For C$_2$H$_6$ (Figure~\ref{fig:public-asci-order-trajectories}a), Krylov convergence is rapid: by $N=13$, the Lanczos DCM energy is already within $0.04$~m$E_h$ of the OOMP2--LCCD limit, which lies near the ASCI+PT2 benchmark and well below the CCSD error. For CN (Figure~\ref{fig:public-asci-order-trajectories}b), OOMP2--LCCD already lies above $E_{\mathrm B}$. Because the finite-order shift is positive, the DCM energy stays further above the benchmark than LCCD at every order. In contrast, for Na$_2$ (Figure~\ref{fig:public-asci-order-trajectories}c), OOMP2--LCCD lies $2.80$~m$E_h$ below $E_{\mathrm B}$. Here, the upward shift pulls the DCM trajectory across the benchmark zero line, reducing the absolute error to $0.18$~m$E_h$ at $N=13$. As the Lanczos energy approaches LCCD at higher orders, this cancellation diminishes. For SO$_2$ (Figure~\ref{fig:public-asci-order-trajectories}d), slower Krylov convergence leaves a large finite-order shift at $N=13$. Although converged OOMP2--LCCD ($16.21$~m$E_h$ error) is more accurate than CCSD ($25.10$~m$E_h$), the finite-order shift at $N=13$ remains large enough that OOMP2--DCM(13) ($27.71$~m$E_h$) has a larger error than CCSD.

Figure~\ref{fig:public-asci-order-trajectories} also separates the finite-order shift ($E_{\mathrm{Lanczos}}-E_{\mathrm{LCCD}}$) from the numerical deviation of the power-moment evaluation ($E_{\mathrm{power}}-E_{\mathrm{Lanczos}}$). In panels (b)--(d), the power-moment curves (orange dashed diamonds) break away from the descending Lanczos trajectories between $N\approx11$ and $N\approx13$ and remain above them. For Na$_2$ (Figure~\ref{fig:public-asci-order-trajectories}c), this numerical stagnation leaves the high-order power-moment energy above the ASCI+PT2 benchmark, whereas the Lanczos energy has already crossed below the benchmark toward the LCCD limit.

\subsection{Effect of preconditioning on convergence}

\begin{figure}[!t]
 \centering
 \includegraphics[width=\textwidth]{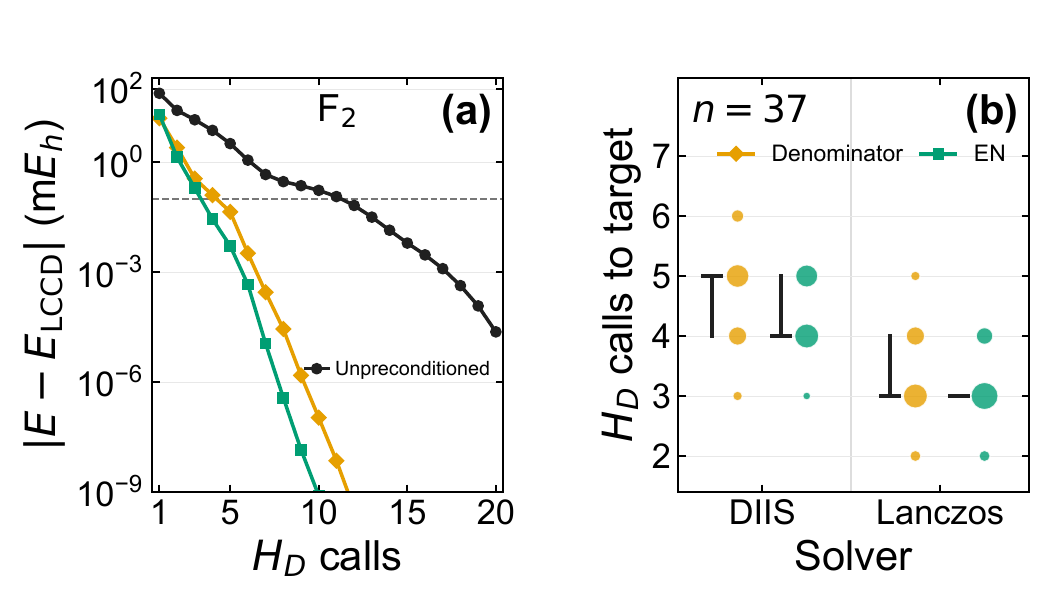}
 \caption{Effect of preconditioning in frozen-core RHF/cc-pVDZ calculations. (a) Absolute energy error from independently converged LCCD for F$_2$, using raw, orbital-denominator, and EN Lanczos. The dashed line marks $0.1$~m$E_h$. Errors below $10^{-9}$~m$E_h$ are outside the plotted range. (b) Applications of $H_D$ required to reach the same sustained target for the 37 closed-shell systems, comparing denominator and EN preconditioning with DIIS and Lanczos. Colored circle areas are proportional to the number of systems at each count. Black vertical intervals span the interquartile range, and black horizontal bars mark medians. All methods reach the target for all systems.}
 \label{fig:en-convergence}
\end{figure}

Because the converged LCCD limit is generally more accurate than finite-order DCM on the same orbitals, a practical question is how few applications of $H_D$ are required to reach LCCD. Figure~\ref{fig:en-convergence}a illustrates the impact of diagonal preconditioning for frozen-core F$_2$/RHF. Unpreconditioned Lanczos requires 12 applications of $H_D$ to reach and remain within $0.1$~m$E_h$ of $E_{\mathrm{LCCD}}$. Orbital-denominator preconditioning cuts this count to five, and Epstein--Nesbet (EN) preconditioning reduces it further to four. For all three F$_2$ runs, independent conjugate-gradient (CG) calculations reproduce the Lanczos energies at every step to within binary64 roundoff ($\leq3.9\times10^{-16}E_h$) and reach the $0.1$~m$E_h$ target in the exact same number of $H_D$ applications, numerically confirming the equivalence established in Section~\ref{sec:preconditioning}.

Across all 37 closed-shell G1 species, orbital-denominator preconditioning lowers the Lanczos operator count for every system, halving the median from six to three applications of $H_D$ (Figure~\ref{fig:en-convergence}b). This speedup accompanies a smaller projected condition number: at rank 20, the median projected condition number $\kappa_2$ drops from $14.04$ without preconditioning to $3.42$ with orbital denominators and $3.04$ with EN (see the supplementary material). Replacing orbital denominators with the full EN diagonal produces smaller, system-dependent changes for Lanczos, keeping the median at three while saving applications in nine systems, leaving 27 unchanged, and adding one application in a single system. Figure~\ref{fig:en-convergence}b also compares preconditioned Lanczos against standard DIIS using the same preconditioners. With orbital denominators and EN, DIIS requires medians of five and four $H_D$ applications, respectively, compared with three for both preconditioned Lanczos variants. The 18 open-shell ROHF radicals follow the same trend, with a median of three applications for both preconditioned Lanczos solvers (see the supplementary material).

\subsection{Fragment additivity}

Converged LCCD is strictly size-consistent for noninteracting closed-shell fragments, yet the original power-moment DCM study reported a persistent size-consistency error of a few m$E_h$ for separated Ne and Ar at high order.\cite{GanoeHeadGordon2023} To separate genuine finite-order behavior from Hankel ill-conditioning, we evaluate the size-consistency error for Ne$\cdots$Ar separated by 100~\AA,
\begin{equation}
 \Delta_{\mathrm{sc}}^{(N)}
 =E_N(\mathrm{NeAr})-E_N(\mathrm{Ne})-E_N(\mathrm{Ar}),
 \label{eq:main-size-consistency-error}
\end{equation}
where the supermolecule and both isolated fragments use the same order $N$ and method, and exact additivity corresponds to $\Delta_{\mathrm{sc}}^{(N)}=0$.

\begin{figure}[!t]
 \centering
 \includegraphics[width=0.73\textwidth]{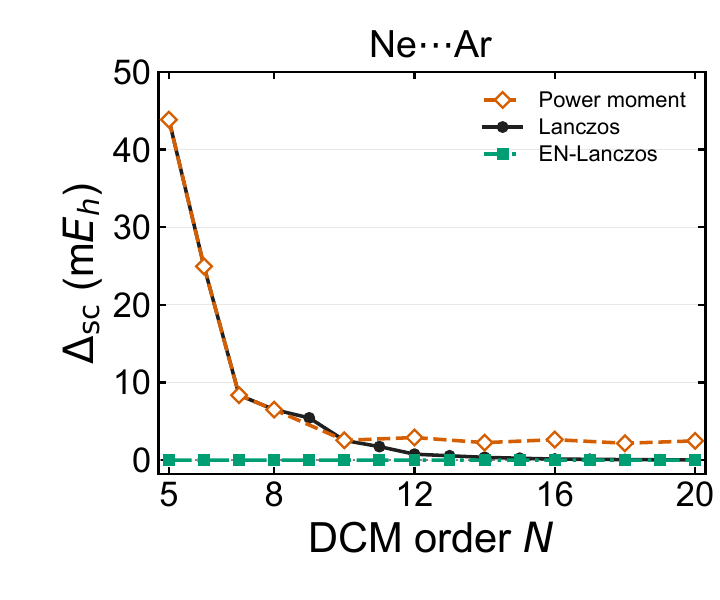}
 \caption{Size-consistency errors for Ne$\cdots$Ar at 100~\AA\ in all-electron RHF/cc-pVDZ calculations, defined by Eq.~\eqref{eq:main-size-consistency-error}. Orange open diamonds reproduce the HF--DCM values in Table~4 of Ref.~\citenum{GanoeHeadGordon2023}. Black circles and green squares show the present unpreconditioned and EN-preconditioned Lanczos results, respectively. The complex and both fragments use rank $r=N-1$, with a separate EN scale for each. The gray dotted line marks zero. Only $N\geq5$ is shown, on a linear scale.}
 \label{fig:main-size-consistency}
\end{figure}

Figure~\ref{fig:main-size-consistency} compares the published power-moment errors with our unpreconditioned and EN-preconditioned Lanczos results. Above $N\approx10$, the power-moment errors stall on a plateau of roughly $2$--$3$~m$E_h$. Removing Hankel ill-conditioning with unpreconditioned Lanczos eliminates this plateau: $\Delta_{\mathrm{sc}}^{(N)}$ continues to decrease smoothly with order, falling to $0.023$~m$E_h$ at $N=20$. The high-order plateau reported previously is therefore a numerical artifact of the power-moment representation rather than a failure of the DCM limit.

Even with exact Lanczos evaluation, however, $\Delta_{\mathrm{sc}}^{(N)}$ remains nonzero at finite order for dissimilar fragments. This behavior follows directly from the Krylov polynomial form of the projected amplitudes in Eq.~\eqref{eq:power-basis-coordinates}:
\begin{equation}
 t_r=-V_r\zeta=-\sum_{q=1}^{r}\zeta_{q+1}H_D^{q-1}g.
 \label{eq:fragment-polynomial}
\end{equation}
In the noninteracting limit, $H_D$ is block-diagonal across the two fragments, so each power $H_D^{q-1}g$ acts independently on Ne and Ar. However, the supermolecule calculation determines a single shared set of $\zeta$ coefficients for both fragments simultaneously, whereas the isolated calculations optimize a separate set for each fragment. Because the two fragments have different $H_D$ spectra, a single low-degree polynomial need not match both optimal fragment polynomials, leaving a finite-order additivity error. (For identical noninteracting fragments such as Ne$_2$, both fragments share the same optimal polynomial and unpreconditioned Lanczos is additive at every order; see the supplementary material.) Once the Krylov subspace closes, each fragment satisfies its own exact LCCD equation and exact additivity is restored.

With EN preconditioning, the energies of Ne$\cdots$Ar, Ne, and Ar each converge within $0.001$~m$E_h$ of their respective LCCD limits by $N=5$, so the size-consistency error is close to zero across the entire range shown in Figure~\ref{fig:main-size-consistency}.

\FloatBarrier
\section{Conclusions}

We have shown that the DCM Hankel equations are algebraically equivalent to the LCCD equations projected onto the Krylov subspace generated by $H_D$ and $g$. At subspace closure, the projected solution satisfies the full LCCD equation and recovers the fixed-reference LCCD energy. Power moments, Chebyshev moments, and fully reorthogonalized Lanczos provide three bases for this same projected response. Across all 55 G1 species, Chebyshev moments and Lanczos continue converging toward LCCD where the power-moment median error stalls. Precision tests on a fixed F$_2$ tridiagonal matrix confirm that binary64 roundoff independently corrupts both moment generation and Hankel evaluation, so replacing the power-moment basis is necessary for stable high-order evaluation.

Stable Lanczos calculations clarify how reference orbitals, finite-order truncation, and preconditioning affect DCM. Against all-electron ASCI+PT2 benchmarks, OOMP2 improves LCCD accuracy relative to HF, giving smaller absolute errors than HF--CCSD for 52 of the 55 species. At DCM(13) and DCM(20), the aggregate errors are larger than for LCCD on the same orbitals, although individual species can benefit from error cancellation when LCCD overcorrelates. In the closed-shell convergence tests, orbital-denominator preconditioning halves the median Lanczos operator count needed to approach LCCD (from six to three) and outperforms DIIS, while EN preconditioning yields smaller, system-dependent further changes. For separated Ne and Ar, the high-order plateau reported with power moments disappears under Lanczos evaluation, the remaining finite-order error reflects sharing one Krylov polynomial across dissimilar fragments, and EN preconditioning brings Ne$\cdots$Ar within $0.001$~m$E_h$ of additivity by $N=5$. When the preconditioned operator is positive definite, preconditioned CG reproduces the same Lanczos sequence with only a short recurrence. Taken together, these results show that DCM is effectively a Krylov--Lanczos (and, for positive-definite operators, conjugate-gradient) solver for LCCD; in practice, solving directly for converged LCCD with preconditioned Krylov iterations avoids both Hankel ill-conditioning and finite-order truncation errors while requiring fewer operator applications than standard DIIS.

\section*{Supplementary Material}

See the supplementary material for endpoint and residual derivations, numerical controls, computational protocols, solver comparisons, and fragment and dissociation tests.

\section*{Acknowledgments}

We acknowledge the high-performance computing (HPC) service from Westlake University. W.D. thanks the funding from the National Natural Science Foundation of China (No.~92677103).

\section*{Author Declarations}

\subsection*{Conflict of Interest}

The authors have no conflicts to disclose.

\subsection*{Author Contributions}

\textbf{Tianzong Mao}: Conceptualization (equal); Data curation (lead); Formal analysis (lead); Investigation (lead); Methodology (lead); Software (lead); Validation (lead); Visualization (lead); Writing -- original draft (lead); Writing -- review \& editing (equal).
\textbf{Wenjie Dou}: Conceptualization (equal); Funding acquisition (lead); Project administration (lead); Resources (lead); Supervision (lead); Writing -- review \& editing (equal).

\section*{Data Availability}

The data that support the findings of this study are available within the article and its supplementary material. Additional raw data and scripts are available from the corresponding author upon reasonable request.

\bibliographystyle{unsrtnat}
\bibliography{references}

\begin{thebibliography}{44}
\providecommand{\natexlab}[1]{#1}
\providecommand{\url}[1]{\texttt{#1}}
\expandafter\ifx\csname urlstyle\endcsname\relax
  \providecommand{\doi}[1]{doi: #1}\else
  \providecommand{\doi}{doi: \begingroup \urlstyle{rm}\Url}\fi

\bibitem[Roothaan(1951)]{Roothaan1951}
C.~C.~J. Roothaan.
\newblock New developments in molecular orbital theory.
\newblock \emph{Rev. Mod. Phys.}, 23\penalty0 (2):\penalty0 69--89, 1951.
\newblock \doi{10.1103/RevModPhys.23.69}.

\bibitem[M{\o}ller and Plesset(1934)]{MollerPlesset1934}
Chr. M{\o}ller and M.~S. Plesset.
\newblock Note on an approximation treatment for many-electron systems.
\newblock \emph{Phys. Rev.}, 46\penalty0 (7):\penalty0 618--622, 1934.
\newblock \doi{10.1103/PhysRev.46.618}.

\bibitem[Shavitt(1977)]{Shavitt1977CI}
Isaiah Shavitt.
\newblock The method of configuration interaction.
\newblock In Henry~F. Schaefer, III, editor, \emph{Methods of Electronic
  Structure Theory}, volume~3 of \emph{Modern Theoretical Chemistry}, pages
  189--275. Plenum Press, New York, 1977.
\newblock \doi{10.1007/978-1-4757-0887-5_6}.

\bibitem[Bartlett and Musia{\l}(2007)]{BartlettMusial2007}
Rodney~J. Bartlett and Monika Musia{\l}.
\newblock Coupled-cluster theory in quantum chemistry.
\newblock \emph{Rev. Mod. Phys.}, 79\penalty0 (1):\penalty0 291--352, 2007.
\newblock \doi{10.1103/RevModPhys.79.291}.

\bibitem[Horn and Weinstein(1984)]{HornWeinstein1984}
David Horn and Marvin Weinstein.
\newblock The $t$ expansion: A nonperturbative analytic tool for {Hamiltonian}
  systems.
\newblock \emph{Phys. Rev. D}, 30\penalty0 (6):\penalty0 1256--1270, 1984.
\newblock \doi{10.1103/PhysRevD.30.1256}.

\bibitem[Cioslowski(1987)]{Cioslowski1987PRL}
Jerzy Cioslowski.
\newblock Connected-moments expansion: A new tool for quantum many-body theory.
\newblock \emph{Phys. Rev. Lett.}, 58\penalty0 (2):\penalty0 83--85, 1987.
\newblock \doi{10.1103/PhysRevLett.58.83}.

\bibitem[Knowles(1987)]{Knowles1987CMX}
Peter~J. Knowles.
\newblock On the validity and applicability of the connected moments expansion.
\newblock \emph{Chem. Phys. Lett.}, 134\penalty0 (6):\penalty0 512--518, 1987.
\newblock \doi{10.1016/0009-2614(87)87184-1}.

\bibitem[Ganoe and Head-Gordon(2023)]{GanoeHeadGordon2023}
Brad Ganoe and Martin Head-Gordon.
\newblock Doubles connected moments expansion: A tractable approximate
  {Horn--Weinstein} approach for quantum chemistry.
\newblock \emph{J. Chem. Theory Comput.}, 19\penalty0 (24):\penalty0
  9187--9201, 2023.
\newblock \doi{10.1021/acs.jctc.3c00929}.

\bibitem[Zhao et~al.(2026)Zhao, Mao, and Dou]{ZhaoMaoDou2026sRIDCM}
Chongxiao Zhao, Tianzong Mao, and Wenjie Dou.
\newblock Stochastic resolution of identity for correlation energy prediction
  via doubles connected moments expansion.
\newblock \emph{J. Chem. Theory Comput.}, 22\penalty0 (16):\penalty0
  8315--8323, August 2026.
\newblock \doi{10.1021/acs.jctc.6c00922}.

\bibitem[Golub and Meurant(2010)]{GolubMeurant2010}
Gene~H. Golub and G{\'e}rard Meurant.
\newblock \emph{Matrices, Moments and Quadrature with Applications}.
\newblock Princeton Series in Applied Mathematics. Princeton University Press,
  Princeton, NJ, 2010.
\newblock ISBN 978-0-691-14341-5.

\bibitem[Higham(2002)]{Higham2002}
Nicholas~J. Higham.
\newblock \emph{Accuracy and Stability of Numerical Algorithms}.
\newblock Society for Industrial and Applied Mathematics, Philadelphia, PA, 2nd
  edition, 2002.
\newblock \doi{10.1137/1.9780898718027}.

\bibitem[Prie et~al.(1994)Prie, Schwall, Mancini, Kraus, and
  Massano]{Prie1994CMXLanczos}
J.~D. Prie, D.~Schwall, J.~D. Mancini, D.~Kraus, and W.~J. Massano.
\newblock On the relation between the connected-moments expansion and the
  {Lanczos} variational scheme.
\newblock \emph{Nuovo Cimento D}, 16\penalty0 (5):\penalty0 433--448, 1994.
\newblock \doi{10.1007/BF02463732}.

\bibitem[Zhuravlev(2022)]{Zhuravlev2022CumulantLanczos}
A.~K. Zhuravlev.
\newblock Cumulant {Lanczos} tridiagonalization for calculation of the
  correlation energy in a molecule.
\newblock \emph{Comput. Theor. Chem.}, 1209:\penalty0 113597, 2022.
\newblock \doi{10.1016/j.comptc.2022.113597}.

\bibitem[Noga et~al.(2002)Noga, Szabados, and Surj{\'a}n]{Noga2002CMXCC}
Jozef Noga, {\'A}gnes Szabados, and P{\'e}ter~R. Surj{\'a}n.
\newblock On the use of connected moments expansion with coupled cluster
  reference.
\newblock \emph{Int. J. Mol. Sci.}, 3\penalty0 (5):\penalty0 508--521, 2002.
\newblock \doi{10.3390/i3050508}.

\bibitem[Ai et~al.(2025)Ai, Zhai, T{\"o}lle, and Chan]{AiZhaiTolleChan2025}
Yuhang Ai, Huanchen Zhai, Johannes T{\"o}lle, and Garnet Kin-Lic Chan.
\newblock Quantum many-body linear algebra, {Hamiltonian} moments, and a
  coupled-cluster inspired framework.
\newblock \emph{J. Chem. Phys.}, 163\penalty0 (1):\penalty0 011101, 2025.
\newblock \doi{10.1063/5.0273952}.

\bibitem[Taube and Bartlett(2009)]{TaubeBartlett2009LCC}
Andrew~G. Taube and Rodney~J. Bartlett.
\newblock Rethinking linearized coupled-cluster theory.
\newblock \emph{J. Chem. Phys.}, 130\penalty0 (14):\penalty0 144112, 2009.
\newblock \doi{10.1063/1.3115467}.

\bibitem[Saad(2003)]{Saad2003}
Yousef Saad.
\newblock \emph{Iterative Methods for Sparse Linear Systems}.
\newblock Society for Industrial and Applied Mathematics, Philadelphia, PA, 2nd
  edition, 2003.
\newblock \doi{10.1137/1.9780898718003}.

\bibitem[Gutknecht and Schmelzer(2009)]{GutknechtSchmelzer2009}
Martin~H. Gutknecht and Thomas Schmelzer.
\newblock The block grade of a block {Krylov} space.
\newblock \emph{Linear Algebra Appl.}, 430\penalty0 (1):\penalty0 174--185,
  2009.
\newblock \doi{10.1016/j.laa.2008.07.008}.

\bibitem[Carter-Fenk(2025)]{CarterFenk2025LinLCCD}
Kay Carter-Fenk.
\newblock Diagrammatic simplification of linearized coupled cluster theory.
\newblock \emph{J. Phys. Chem. A}, 129\penalty0 (31):\penalty0 7251--7260,
  2025.
\newblock \doi{10.1021/acs.jpca.5c03203}.

\bibitem[Wei{\ss}e et~al.(2006)Wei{\ss}e, Wellein, Alvermann, and
  Fehske]{Weisse2006KPM}
Alexander Wei{\ss}e, Gerhard Wellein, Andreas Alvermann, and Holger Fehske.
\newblock The kernel polynomial method.
\newblock \emph{Rev. Mod. Phys.}, 78\penalty0 (1):\penalty0 275--306, 2006.
\newblock \doi{10.1103/RevModPhys.78.275}.

\bibitem[Lanczos(1950)]{Lanczos1950}
Cornelius Lanczos.
\newblock An iteration method for the solution of the eigenvalue problem of
  linear differential and integral operators.
\newblock \emph{J. Res. Natl. Bur. Stand.}, 45\penalty0 (4):\penalty0 255--282,
  1950.
\newblock \doi{10.6028/jres.045.026}.

\bibitem[Paige(1976)]{Paige1976LanczosError}
C.~C. Paige.
\newblock Error analysis of the {Lanczos} algorithm for tridiagonalizing a
  symmetric matrix.
\newblock \emph{IMA J. Appl. Math.}, 18\penalty0 (3):\penalty0 341--349, 1976.
\newblock \doi{10.1093/imamat/18.3.341}.

\bibitem[Simon(1984)]{Simon1984LanczosReorthogonalization}
Horst~D. Simon.
\newblock The {Lanczos} algorithm with partial reorthogonalization.
\newblock \emph{Math. Comp.}, 42\penalty0 (165):\penalty0 115--142, 1984.
\newblock \doi{10.1090/S0025-5718-1984-0725988-X}.

\bibitem[Greenbaum(1989)]{Greenbaum1989Lanczos}
Anne Greenbaum.
\newblock Behavior of slightly perturbed {Lanczos} and conjugate-gradient
  recurrences.
\newblock \emph{Linear Algebra Appl.}, 113:\penalty0 7--63, 1989.
\newblock \doi{10.1016/0024-3795(89)90285-1}.

\bibitem[Purvis and Bartlett(1981)]{PurvisBartlett1981RLE}
George~D. Purvis, III and Rodney~J. Bartlett.
\newblock The reduced linear equation method in coupled cluster theory.
\newblock \emph{J. Chem. Phys.}, 75\penalty0 (3):\penalty0 1284--1292, 1981.
\newblock \doi{10.1063/1.442131}.

\bibitem[Yang et~al.(2020)Yang, Brabec, Veis, Williams-Young, and
  Kowalski]{Yang2020NewtonKrylovCC}
Chao Yang, Jiri Brabec, Libor Veis, David~B. Williams-Young, and Karol
  Kowalski.
\newblock Solving coupled cluster equations by the {Newton Krylov} method.
\newblock \emph{Front. Chem.}, 8:\penalty0 590184, 2020.
\newblock \doi{10.3389/fchem.2020.590184}.

\bibitem[Epstein(1926)]{Epstein1926}
Paul~S. Epstein.
\newblock The {Stark} effect from the point of view of {Schr{\"o}dinger's}
  quantum theory.
\newblock \emph{Phys. Rev.}, 28\penalty0 (4):\penalty0 695--710, 1926.
\newblock \doi{10.1103/PhysRev.28.695}.

\bibitem[Nesbet(1955)]{Nesbet1955}
R.~K. Nesbet.
\newblock Configuration interaction in orbital theories.
\newblock \emph{Proc. R. Soc. London, Ser. A}, 230\penalty0 (1182):\penalty0
  312--321, 1955.
\newblock \doi{10.1098/rspa.1955.0134}.

\bibitem[Benzi(2002)]{Benzi2002}
Michele Benzi.
\newblock Preconditioning techniques for large linear systems: A survey.
\newblock \emph{J. Comput. Phys.}, 182\penalty0 (2):\penalty0 418--477, 2002.
\newblock \doi{10.1006/jcph.2002.7176}.

\bibitem[Hestenes and Stiefel(1952)]{HestenesStiefel1952}
Magnus~R. Hestenes and Eduard~L. Stiefel.
\newblock Methods of conjugate gradients for solving linear systems.
\newblock \emph{J. Res. Natl. Bur. Stand.}, 49\penalty0 (6):\penalty0 409--436,
  1952.
\newblock \doi{10.6028/jres.049.044}.

\bibitem[Wormer et~al.(1982)Wormer, Visser, and
  Paldus]{WormerVisserPaldus1982CG}
Paul E.~S. Wormer, F.~Visser, and Josef Paldus.
\newblock Conjugate gradient method for the solution of linear equations:
  Application to molecular electronic structure calculations.
\newblock \emph{J. Comput. Phys.}, 48\penalty0 (1):\penalty0 23--44, 1982.
\newblock \doi{10.1016/0021-9991(82)90033-X}.

\bibitem[Dunning(1989)]{Dunning1989}
Thom~H. Dunning, Jr.
\newblock Gaussian basis sets for use in correlated molecular calculations. i.
  the atoms boron through neon and hydrogen.
\newblock \emph{J. Chem. Phys.}, 90\penalty0 (2):\penalty0 1007--1023, 1989.
\newblock \doi{10.1063/1.456153}.

\bibitem[Woon and Dunning(1993)]{WoonDunning1993}
David~E. Woon and Thom~H. Dunning, Jr.
\newblock Gaussian basis sets for use in correlated molecular calculations.
  {III}. the atoms aluminum through argon.
\newblock \emph{J. Chem. Phys.}, 98\penalty0 (2):\penalty0 1358--1371, 1993.
\newblock \doi{10.1063/1.464303}.

\bibitem[Prascher et~al.(2011)Prascher, Woon, Peterson, Dunning, and
  Wilson]{Prascher2011}
Benjamin~P. Prascher, David~E. Woon, Kirk~A. Peterson, Thom~H. Dunning, Jr.,
  and Angela~K. Wilson.
\newblock Gaussian basis sets for use in correlated molecular calculations.
  {VII}. valence, core-valence, and scalar relativistic basis sets for {Li},
  {Be}, {Na}, and {Mg}.
\newblock \emph{Theor. Chem. Acc.}, 128\penalty0 (1):\penalty0 69--82, 2011.
\newblock \doi{10.1007/s00214-010-0764-0}.

\bibitem[Smith et~al.(2020)Smith, Burns, Simmonett, Parrish, Schieber,
  Galvelis, Kraus, Kruse, Di~Remigio, Alenaizan, James, Lehtola, Misiewicz,
  Scheurer, Shaw, Schriber, Xie, Glick, Sirianni, O'Brien, Waldrop, Kumar,
  Hohenstein, Pritchard, Brooks, Schaefer, Sokolov, Patkowski, DePrince,
  Bozkaya, King, Evangelista, Turney, Crawford, and Sherrill]{Psi4_2020}
Daniel G.~A. Smith, Lori~A. Burns, Andrew~C. Simmonett, Robert~M. Parrish,
  Matthew~C. Schieber, Raimondas Galvelis, Peter Kraus, Holger Kruse, Roberto
  Di~Remigio, Asem Alenaizan, Andrew~M. James, Susi Lehtola, Jonathon~P.
  Misiewicz, Maximilian Scheurer, Robert~A. Shaw, Jeffrey~B. Schriber, Yi~Xie,
  Zachary~L. Glick, Dominic~A. Sirianni, Joseph~Senan O'Brien, Jonathan~M.
  Waldrop, Ashutosh Kumar, Edward~G. Hohenstein, Benjamin~P. Pritchard,
  Bernard~R. Brooks, Henry~F. Schaefer, III, Alexander~Yu. Sokolov, Konrad
  Patkowski, A.~Eugene DePrince, III, U{\u g}ur Bozkaya, Rollin~A. King,
  Francesco~A. Evangelista, Justin~M. Turney, T.~Daniel Crawford, and C.~David
  Sherrill.
\newblock {Psi4} 1.4: Open-source software for high-throughput quantum
  chemistry.
\newblock \emph{J. Chem. Phys.}, 152\penalty0 (18):\penalty0 184108, 2020.
\newblock \doi{10.1063/5.0006002}.

\bibitem[Tubman et~al.(2020)Tubman, Freeman, Levine, Hait, Head-Gordon, and
  Whaley]{Tubman2020ASCI}
Norm~M. Tubman, C.~Daniel Freeman, Daniel~S. Levine, Diptarka Hait, Martin
  Head-Gordon, and K.~Birgitta Whaley.
\newblock Modern approaches to exact diagonalization and selected configuration
  interaction with the adaptive sampling {CI} method.
\newblock \emph{J. Chem. Theory Comput.}, 16\penalty0 (4):\penalty0 2139--2159,
  2020.
\newblock \doi{10.1021/acs.jctc.8b00536}.

\bibitem[Watts et~al.(1993)Watts, Gauss, and
  Bartlett]{WattsGaussBartlett1993ROHF}
John~D. Watts, J{\"u}rgen Gauss, and Rodney~J. Bartlett.
\newblock Coupled-cluster methods with noniterative triple excitations for
  restricted open-shell {Hartree--Fock} and other general single determinant
  reference functions. energies and analytical gradients.
\newblock \emph{J. Chem. Phys.}, 98\penalty0 (11):\penalty0 8718--8733, 1993.
\newblock \doi{10.1063/1.464480}.

\bibitem[Smith et~al.(2005)Smith, King, and
  Crawford]{SmithKingCrawford2005ROHF}
Christopher~E. Smith, Rollin~A. King, and T.~Daniel Crawford.
\newblock Coupled cluster methods including triple excitations for excited
  states of radicals.
\newblock \emph{J. Chem. Phys.}, 122\penalty0 (5):\penalty0 054110, 2005.
\newblock \doi{10.1063/1.1835953}.

\bibitem[Bozkaya et~al.(2011)Bozkaya, Turney, Yamaguchi, Schaefer, and
  Sherrill]{Bozkaya2011OMP2}
U{\u g}ur Bozkaya, Justin~M. Turney, Yukio Yamaguchi, Henry~F. Schaefer, III,
  and C.~David Sherrill.
\newblock Quadratically convergent algorithm for orbital optimization in the
  orbital-optimized coupled-cluster doubles method and in orbital-optimized
  second-order {M\o ller--Plesset} perturbation theory.
\newblock \emph{J. Chem. Phys.}, 135\penalty0 (10):\penalty0 104103, 2011.
\newblock \doi{10.1063/1.3631129}.

\bibitem[Purvis and Bartlett(1982)]{PurvisBartlett1982CCSD}
George~D. Purvis, III and Rodney~J. Bartlett.
\newblock A full coupled-cluster singles and doubles model: The inclusion of
  disconnected triples.
\newblock \emph{J. Chem. Phys.}, 76\penalty0 (4):\penalty0 1910--1918, 1982.
\newblock \doi{10.1063/1.443164}.

\bibitem[Raghavachari et~al.(1989)Raghavachari, Trucks, Pople, and
  Head-Gordon]{Raghavachari1989CCSDT}
Krishnan Raghavachari, Gary~W. Trucks, John~A. Pople, and Martin Head-Gordon.
\newblock A fifth-order perturbation comparison of electron correlation
  theories.
\newblock \emph{Chem. Phys. Lett.}, 157\penalty0 (6):\penalty0 479--483, 1989.
\newblock \doi{10.1016/S0009-2614(89)87395-6}.

\bibitem[Pulay(1980)]{Pulay1980}
P{\'e}ter Pulay.
\newblock Convergence acceleration of iterative sequences. the case of {SCF}
  iteration.
\newblock \emph{Chem. Phys. Lett.}, 73\penalty0 (2):\penalty0 393--398, 1980.
\newblock \doi{10.1016/0009-2614(80)80396-4}.

\bibitem[Pulay(1982)]{Pulay1982}
P{\'e}ter Pulay.
\newblock Improved {SCF} convergence acceleration.
\newblock \emph{J. Comput. Chem.}, 3\penalty0 (4):\penalty0 556--560, 1982.
\newblock \doi{10.1002/jcc.540030413}.

\bibitem[Scuseria et~al.(1986)Scuseria, Lee, and
  Schaefer]{ScuseriaLeeSchaefer1986DIIS}
Gustavo~E. Scuseria, Timothy~J. Lee, and Henry~F. Schaefer, III.
\newblock Accelerating the convergence of the coupled-cluster approach: The use
  of the {DIIS} method.
\newblock \emph{Chem. Phys. Lett.}, 130\penalty0 (3):\penalty0 236--239, 1986.
\newblock \doi{10.1016/0009-2614(86)80461-4}.

\end{thebibliography}

\end{document}